\documentclass[aps,prl,twocolumn,preprintnumbers,amssymb,nobibnotes,nofootinbib,longbibliography,superscriptaddress]{revtex4-2}
\usepackage[utf8]{inputenc}
\usepackage[T1]{fontenc}

\usepackage{amsmath, amsfonts, amssymb}
\usepackage{mathtools}
\usepackage{physics}
\usepackage{graphicx}
\usepackage{svg}
\usepackage{booktabs}
\usepackage{array}
\usepackage{enumitem}
\usepackage{hyperref}
\usepackage{slashed}
\usepackage{float}

\hypersetup{%
    colorlinks=true,%
    allcolors={blue!60!black}%
}

\newcommand{\as}{a_s}
\newcommand{\CS}{\textcolor{blue!60!black}}
\newcommand{\nf}{n_f}

\allowdisplaybreaks[1]
\usepackage{cleveref}

\graphicspath{ {figures/} }
\newcommand{\FDiag}[2]{
\begin{minipage}{0.155\textwidth}
\begin{center}
\CS{#1}\\[-2ex]
\includegraphics[angle=-90,width=\textwidth]{#2}
\end{center}
\end{minipage}
\hspace*{-2ex}
}

\usepackage{easy-todo}

\begin{document}

\title{The four-loop singlet splitting functions in QCD}

\author{Thomas~Gehrmann}
\email{thomas.gehrmann@uzh.ch}
\affiliation{Physik-Institut, Universit\"at Z\"urich, Winterthurerstrasse 190, 8057 Z\"urich, Switzerland}

\author{Andreas von Manteuffel}
\email{manteuffel@ur.de}
\affiliation{Institut f\"ur Theoretische Physik, Universit\"at Regensburg, 93040 Regensburg, Germany}

\author{Max Schneider}
\email{max.schneider@physik.uzh.ch}
\affiliation{Physik-Institut, Universit\"at Z\"urich, Winterthurerstrasse 190, 8057 Z\"urich, Switzerland}

\author{Vasily Sotnikov}
\email{sotnikov@uni-mainz.de}
\affiliation{Institute of Physics, Johannes Gutenberg University Mainz, Staudinger Weg 7, 55099 Mainz, Germany}
\affiliation{Physik-Institut, Universit\"at Z\"urich, Winterthurerstrasse 190, 8057 Z\"urich, Switzerland}

\author{Tong-Zhi Yang}
\email{tongzhi.yang@m.scnu.edu.cn}
\affiliation{State Key Laboratory of Nuclear Physics and Technology, Institute of Quantum Matter,
South China Normal University, Guangzhou 510006, China}
\affiliation{South China Center for Particle and Nuclear Physics, South China Normal University, Guangzhou 510006, China}
\affiliation{Guangdong Basic Research Center of Excellence for Structure and Fundamental Interactions of Matter,
Guangdong Provincial Key Laboratory of Nuclear Science, Guangzhou 510006, China}

\date{\today}

\begin{abstract}
The QCD splitting functions determine the evolution of quark and gluon distributions in the proton with their resolution scale.
The mixing of quark and gluon distributions is described by the singlet splitting functions, which we compute to four loops in QCD. 
The exact results confirm several conjectures about their analytic structure and determine their asymptotic behavior at small and large momentum fractions.
Together with the known non-singlet results, our calculation establishes the complete analytic form of the QCD evolution kernels for the proton structure through four loops.
\end{abstract}

\maketitle

\preprint{ZU-TH 59/26}
\preprint{MITP-26-074}

\textit{Introduction.}
The inner structure of the proton is described in terms
of parton distribution functions (PDFs), which denote 
the probabilities for quarks, anti-quarks 
and gluons to carry a  fraction $x$ of the proton's longitudinal momentum. 
These PDFs are universal process-independent quantities that 
depend on the resolution scale $\mu^2$ at which the proton 
structure is probed, and their $\mu^2$ evolution 
is determined by the parton-to-parton splitting 
functions $P(x)$, 
which enter as kernels into  the 
Dokshitzer-Gribov-Lipatov-Altarelli-Parisi (DGLAP) evolution equations~\cite{Gribov:1972ri,Altarelli:1977zs,Dokshitzer:1977sg}. The boundary conditions to the DGLAP 
integro-differential equations encode the non-perturbative 
bound-state dynamics of the proton. They are typically 
determined from a global fit to data on different 
collider processes covering a substantial range of 
resolution scales. 

The splitting functions have been 
derived in perturbative QCD at one loop~\cite{Gribov:1972ri,Altarelli:1977zs,Dokshitzer:1977sg,Gross:1974cs,Politzer:1974fr},
two loops~\cite{Floratos:1977au,Floratos:1978ny,Gonzalez-Arroyo:1979guc,Curci:1980uw,Furmanski:1980cm,Hamberg:1991qt}
and three loops~\cite{Moch:2004pa,Vogt:2004mw,Blumlein:2021enk,Blumlein:2021ryt,Gehrmann:2023ksf} in analytical form. These enable  PDF fits up to  next-to-next-to-leading order (NNLO) accuracy. 
At four loops, 
approximate expressions for 
the splitting functions~\cite{Falcioni:2023luc,Falcioni:2023vqq,Falcioni:2024xyt,Falcioni:2024qpd,Falcioni:2025hfz} have been derived and are being used in PDF determinations~\cite{McGowan:2022nag,Cooper-Sarkar:2024crx,NNPDF:2024nan,Cridge:2024icl,Hampson:2025pvi,Karlberg:2025hxk} at next-to-next-to-next-leading order (N3LO). For the splitting functions that determine the 
evolution of non-singlet combinations of quark distributions and 
for the singlet quark-to-quark splitting function,
these approximations were recently superseded by 
 exact computations~\cite{Gehrmann:2026qbl,Gehrmann:2026dai}. 

The DGLAP evolution equations in the flavour-singlet sector read: 
\begin{equation}
 \frac{\dd}{\dd\log\mu^2}
 \begin{pmatrix}q_s\\g\end{pmatrix}
 =
 \begin{pmatrix}P_{qq}&P_{qg}\\P_{gq}&P_{gg}\end{pmatrix}
 \otimes
 \begin{pmatrix}q_s\\g\end{pmatrix},
 \label{eq:dglap}
\end{equation}
where  $q_s=\sum_{f=1}^{\nf}(q_f+\bar q_f)$ and $g$ 
are the 
quark singlet (with $\nf$ quark flavours)  and gluon PDFs, respectively, and 
$\otimes$ denotes a convolution in the momentum fraction $x$.
The splitting functions are expanded as $P_{ij}(x)=\sum_{k\geq0}\as^{k+1}P_{ij}^{(k)}(x)$, with $\as=\alpha_s(\mu^2)/(4\pi)$, and are related to 
corresponding anomalous dimensions  by
\begin{equation}
 \gamma_{ij}^{(k)}(n)
 =-\int_0^1\dd x\,x^{n-1}P_{ij}^{(k)}(x).
 \label{eq:conventions}
\end{equation}
The $\gamma_{ij}$ govern the scale evolution 
of the twist-two quark singlet and gluon operators
\begin{align}
    \mathcal{O}_q &= \frac12 \bar{\Psi} \slashed{\Delta} (iD)^{n-1} \Psi \,,\\
    \mathcal{O}_g &= -\frac12 G_{\mu}^a \left( (iD)^{n-2} G^{\mu} \right)^a
\end{align}
at spin $n$ ($D=\Delta_\mu D^\mu$, $G_\mu = G_{\mu\nu} \Delta^\nu$) and can be extracted from their renormalization constants.

 At higher loop orders, a direct computation of the splitting 
 functions becomes very demanding, while the 
 corresponding operator anomalous dimensions can be determined in a more 
 targeted manner, especially for low values of $n$. The currently 
 available approximate four-loop results are based on the computation of 
 a finite number of their moments~\cite{Falcioni:2023luc,Falcioni:2023vqq,Falcioni:2024xyt,Falcioni:2024qpd,Falcioni:2025hfz}.
 To obtain exact expressions for the splitting functions requires the 
 calculation of the anomalous dimensions for symbolic $n$. 
 In this letter, we develop several conceptual innovations that enable 
 us to determine the singlet anomalous dimensions to four-loop order. 
 The resulting knowledge on the analytical form of the 
 singlet splitting functions to this loop order does not 
 only eliminate the uncertainty associated 
with the currently available approximations but also allows us to 
perform 
in-depth studies of their structural properties and asymptotic 
behavior.

\textit{Renormalization}.

The singlet operators mix under renormalization with themselves and additional gauge-variant twist-two operators~\cite{Gross:1974cs,Dixon:1974ss,Kluberg-Stern:1974nmx,Kluberg-Stern:1975ebk,Hamberg:1991qt,Falcioni:2022fdm,Gehrmann:2023ksf,Falcioni:2024xav}:
\begin{align}\label{eq:OPErenorm}
    \left(\begin{array}{c} \mathcal{O}_q \\ \mathcal{O}_g \end{array} \right)^\text{R} = \left( \begin{array}{cc} Z_{qq} & Z_{qg} \\ Z_{gq} & Z_{gg} \end{array} \right) \left( \begin{array}{c} \mathcal{O}_q \\ \mathcal{O}_g \end{array} \right)^\text{B} + \left( \begin{array}{c} \left[Z\mathcal{O}\right]_q \\ \left[Z\mathcal{O}\right]_g \end{array} \right) \,.
\end{align}
The renormalization matrix $Z=\left(Z_{ij}\right)$ defines the anomalous dimension $\gamma = \left(\gamma_{ij}\right)$ by the following matrix differential equation:
\begin{align}
     \frac{\dd}{\dd\log\mu^2} Z(\mu,n) = - \gamma(\mu,n) \cdot Z(\mu,n)\,.
\end{align}
In principle, one can decompose the gauge-variant operators into renormalization factors and basis elements, $\left[Z\mathcal{O}\right]_i = \sum_\alpha Z'_{i,\alpha} \mathcal{O}_\alpha'$ ($i=q,g$). In \cite{Falcioni:2022fdm} the form of $\mathcal{O}_\alpha'$ was restricted to
\begin{equation} \label{eq:CTop1}
    \begin{aligned}[b]
        \mathcal{O}^\text{GV} &= (D_\mu G^{\mu\nu} \Delta_\nu)^a R^a + g \bar{ \Psi } \slashed{\Delta} R \Psi\\
        &+ (\Delta \cdot \partial \Bar{c})^a \left(ig [c,R]^a - \frac{\delta R^a}{\delta A_\mu^b} (D_\mu c)^b \right)
    \end{aligned}
\end{equation}
with a generating functional $R = T^a R^a(\partial, A)$ depending on $\partial = \Delta^\mu \partial_\mu$ and $ A^a=\Delta^\mu A_\mu^a$. The functional can be expanded in the number $r$ of gluon fields $R^a = \sum_{r=1}^\infty g^{r-1} R_r^a$ with
\begin{align} \label{eq:CTgenR}
    R_r^a = \sum_{l_1,\dots,l_r\geq 0} C_{r,l_1\dots l_r}^{a,a_1\dots a_r} \, (i\partial)^{l_1} A^{a_1} \cdots (i\partial)^{l_r} A^{a_r} \,,
\end{align}
and the restriction $l_1+\dots+l_r + r = n-1$ for Mellin moment $n$. The three terms of Eq.~(\ref{eq:CTop1}) are called gluon, quark and ghost counter-term operator (CTO) respectively.
The first two are also called equation of motion (EOM) operators because they are proportional to the EOM of the Yang-Mills Lagrangian arising from the variation of the Yang-Mills action under a general field redefinition.
The ghost CTO is a consequence of the quantization of the classical Yang-Mills Lagrangian together with the EOM operator under a generalised BRST symmetry $\delta_\Delta$ that takes the field redefinitions into account:
\begin{align}
	\mathcal{L} &= \mathcal{L}_{cl} + Q \mathcal{O}_A \,\to\, \mathcal{L}_{cl} + \mathcal{O}_{EOM} + (Q+Q_\Delta) \mathcal{O}_A, \\
	\mathcal{O}_A &= \Bar{c}^a \left(\partial^\mu A_\mu^a + \frac{\xi}{2} B^a\right).
\end{align}
The additional part to the BRST operator $Q_\Delta$ \cite{Falcioni:2022fdm} is defined by $Q_\Delta \phi = 0$ for every $\phi\in\{\Psi, \Bar{\Psi}, c^a,\Bar{c}^a,B^a\}$ with the usual auxiliary scalar field $B^a$ and
\begin{align}
    Q_\Delta A_\mu^a = \Delta_\mu \left( i g [c,R]^a - \frac{\delta R^a}{\delta A_\nu^b} (D_\nu c)^b \right).
\end{align}

In previous calculations with symbolic $n$ \cite{Gehrmann:2023ksf}, the three terms in $\mathcal{O}^\text{GV}$ have been determined separately by resolving the $\epsilon$ divergence in the following off-shell operator matrix elements (OMEs):
\begin{equation}\label{eq:CTomes}
    \begin{aligned}[b]
        \langle g| \mathcal{O}_i^\text{R}| g + (E-2) g \rangle &\to Z_{ig} \text{ and gluon CTO}\,,\\
        \langle q| \mathcal{O}_i^\text{R}| q + (E-2) g \rangle &\to Z_{iq} \text{ and quark CTO}\,,\\
        \langle c| \mathcal{O}_i^\text{R}| c + (E-2) g \rangle &\to \text{ghost CTO}\,.
    \end{aligned}
\end{equation}
Each such $L$-loop OME with $E$ legs depends on CTOs of lower-loop order and lower legs, and determines the corresponding $L$-loop $E$-leg CTOs and $Z_{ij}$ for $E=2$. Thus, determining $Z_{ij}$ from the four-loop two-leg OMEs would require the calculation of all CTOs with up to five legs at one loop and four legs at two loops. All CTOs were computed in~\cite{Gehrmann:2023ksf,Gehrmann:2024ggw,Falcioni:2024xav} except of two-loop four-leg CTOs. Their calculation can be considerably simplified by exploiting the common dependence of the CTOs on the generating functional $R$.

Since $\mathcal{O}^\text{GV}$ in Eq.~(\ref{eq:CTop1}) is linear in the generating functional we can directly perform the decomposition of $\left[Z\mathcal{O}\right]_i$ at the level of the generating functional,
\begin{align} \label{eq:CTsplit}
    R_r^a \to \sum_\alpha Z_{i,r,\alpha} R_{r,\alpha}^a = Z_{iA} R_{1,r}^a + \sum_{L=2}^\infty \left[ZR\right]_{i,L,r}^a\,.
\end{align}
Eq.~(\ref{eq:CTgenR}) has only one possible form for $r=1$, namely $R_1^a = C_n (i\partial)^{n-2} A^a$. This fixes the structure of every two-leg CTO to be $\mathcal{O}_{ABC}$ from \cite{Gehrmann:2023ksf} and further proves that the renormalization factors of $\mathcal{O}_{A}, \mathcal{O}_{B}$ and $\mathcal{O}_{C}$ are always the same. We observe that at one-loop order this renormalization factor is a common factor of every CTO such that it is convenient to distinguish between structures that appear at one-loop order $R_{1,r}^a$ with the renormalization constants $Z_{iA}$ and higher-loop structures. Note that $\left[ZR\right]_{i,L,1}^a = 0$ because the case of $r=1$ is always covered by $R_{1,1}^a$.

\begin{figure*}[t]
\centering
 \FDiag{$P_{qq}^{(3)}$}{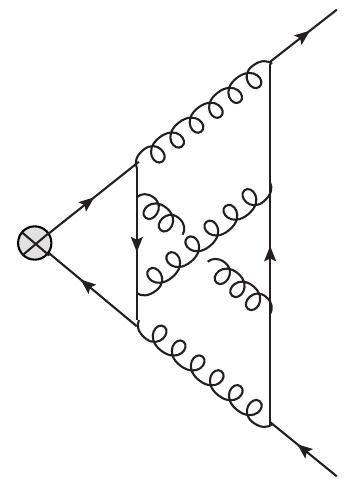}\qquad
 \FDiag{$P_{qg}^{(3)}$}{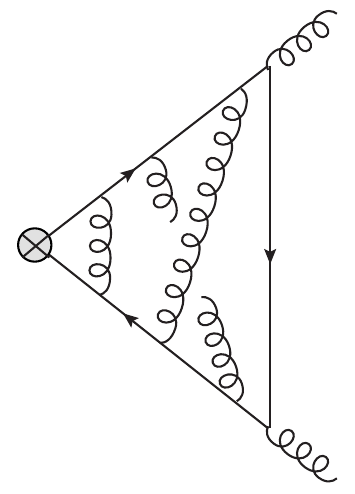}\qquad
 \FDiag{$P_{gq}^{(3)}$}{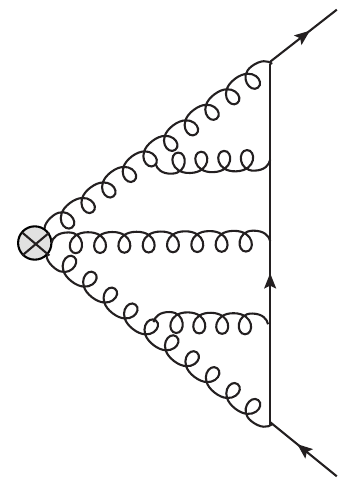}\qquad
 \FDiag{$P_{gg}^{(3)}$}{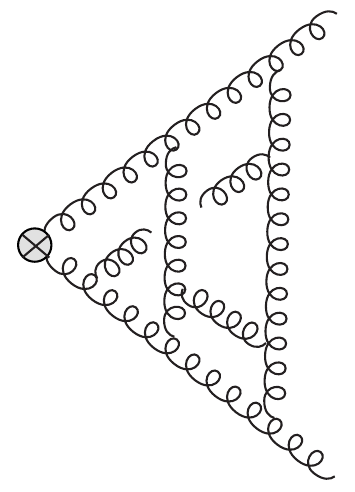}
\\[-1ex]
\caption{\label{fig:diags}Sample Feynman diagrams for off-shell quark and gluon self energies with an operator insertion (crossed vertex) contributing to different four-loop splitting functions $P_{ij}^{(3)}$.
Curly and straight lines denote gluons and quarks, respectively.
}
\end{figure*}

To evaluate OMEs, we only need the Feynman rules of the gauge-variant CTOs. The ghost CTO always contains one ghost-anti-ghost field pair. For $E\geq 2$ legs, we get the Feynman rule formula $\Delta^{\mu_3}\cdots \Delta^{\mu_E} \, \Delta\cdot p_2$ times
\begin{equation} \label{eq:CTgho}
    \begin{aligned}[b]
        &\Delta \cdot p_1 \, \mathcal{R}^{a_2}_{E-1}(a_1,p_1,a_3,p_3, \dots, a_E,p_E)\\
        &\;\;- i f^{a_1 a_2 b} \, \mathcal{R}^b_{E-2}(a_3,p_3,\dots,a_E,p_E)
        + i \sum_{k=3}^E f^{a_1 b a_k} \\
        &\;\; \mathcal{R}_{E-2}^{a_2}(b,p_2+p_k, a_3,p_3, \dots,\hat{a}_k,\hat{p}_k, \dots, a_E,p_E)\,,
    \end{aligned}
\end{equation}
where $p_k$ are the incoming momenta, $a_k$ the color indices, $\mu_k$ the Lorentz indices of the external particles and $\hat{x}$ means omitting argument $x$. $k=1$ corresponds to the anti-ghost, $k=2$ to the ghost and $3\leq k\leq E$ correspond to the external gluons. Furthermore, $\mathcal{R}_r$ is the generating functional $R_r$ promoted to a Feynman rule
\begin{align}
    \frac{\delta}{\delta A_1} \cdots \frac{\delta}{\delta A_r} R^a_{r} = \mathcal{R}^a_r(a_1,p_1,\dots,a_r,p_r)\,,
\end{align}
which amounts to a symmetrization over the coefficients $C_{r,l_1\dots l_r}^{a,a_1\dots a_r}$. The key observation in Eq.~(\ref{eq:CTgho}) is that the $r$-leg Feynman rule of the generating functional $\mathcal{R}_r$ can be easily read out of the Feynman rule of the ghost operator with $(r+1)$ legs if the previous generating functional $\mathcal{R}_{r-1}$ is known. Furthermore, the gluon and quark CTO Feynman rule with $E$ legs depend also only on $\mathcal{R}^a_r$ with $r\leq E-1$.
Therefore, to determine every CTO, it is sufficient to calculate only the ghost OMEs, determine $\mathcal{R}_{r}$ with Eq.~(\ref{eq:CTgho}) recursively from the results and reconstruct the gluon and quark CTO Feynman rules.
The decomposition in Eq.~(\ref{eq:CTsplit}) explains how this works to every loop order, namely we start at $r=1$ (two leg OME) to determine the contribution to $Z_{iA}$ and then we calculate ghost OMEs with higher number of legs to get the structures $R_{1,r}^a$ at one loop or $\left[ZR\right]_{i,L,r}^a$ at $L$-loop order.

As shown in Eq.~(\ref{eq:CTgho}), the Feynman rule for the ghost CTO has the Lorentz structure $\Delta^{\mu_3}\cdots\Delta^{\mu_E}$ and depends on the external momenta only through $\Delta\cdot p_k$, since derivatives enter the generating functional only through $\Delta^\mu\partial_\mu$. We determine this rule from the $E$-leg OME $\langle c|\mathcal{O}_i^\text{R}|c+(E-2)g\rangle$ at the corresponding loop order. Since the CTO Feynman rules are independent of the scalar products $p_k\cdot p_l$, we can set all of them to zero after introducing a massive regulator $m$ in each propagator~\cite{Misiak:1994zw, Chetyrkin:1997fm,Luthe:2017ttg,vonManteuffel:2025swv}.

This simplification has some subtleties. First of all, as in~\cite{Chetyrkin:1997fm,Luthe:2017ttg}, we now need to include also additional purely gluonic auxiliary counter-terms proportional to $m^2$. Besides the counter-term $\delta Z_m m^2 A^a_\mu A^{a\mu}$ arising in QCD, we also need the new operator
\begin{align}
    \mathcal{O}^{m} = m^2 A^a \bar{R}^a
\end{align}
where $\bar{R}^a$ is another generating functional that has the same restrictions as $R^a$ in Eq.~(\ref{eq:CTgenR}). This is the only possible form of a twist-two operator proportional to $m^2$.
Secondly, the introduction of $m$ would in principle enable contributions from diagrams with snails, which were zero in the original massless theory. Such diagrams would require CTO with several additional legs at lower loop orders. However, it turns out that snail diagrams only affect the auxiliary counter-terms $\delta Z_m$ and $\mathcal{O}^m$ such that every other CTO remains unchanged if we consistently discard snails in every OME and every calculation of the pure QCD renormalization constants. We checked this fact for every one-loop CTO up to six legs, every two-loop CTO up to three legs and every pure QCD renormalization constant up to three loops.

On the other hand, the massive regulator enables very important simplifications. Since the result depends only on $\Delta\cdot p_k$ we can fix every external momentum to $p_k^\mu = \Delta\cdot p_k \; p^\mu$ with some auxiliary momentum $p$ and $\Delta \cdot p = 1$. This enables partial fractions among previously independent propagators and reduces the complexity of the IBP reduction of the integrals by a substantial amount.

\textit{Computation.}
To compute the four-loop anomalous dimensions, we evaluate two-leg off-shell gluon and quark OMEs up to four loops, see \cref{fig:diags}, and to derive the required CTO Feynman rules, we evaluate ghost off-shell OMEs as in Eq.~(\ref{eq:CTomes}) up to five legs at one loop and four legs at two loops.
An auxiliary parameter $t$ encodes the spin-dependent factors such as $(\Delta\cdot k)^n$ in the expansion of linear propagators~\cite{Ablinger:2012qm,Ablinger:2014nga}.
We generate $\mathcal{O}(10^5)$ diagrams~\cite{Nogueira:1991ex,Vermaseren:2000nd,Davies:2026cci,vanRitbergen:1998pn} (see \cref{fig:diags} for examples) and map the resulting scalar integrals, with numerator degree up to six, to integral families.
For the four-loop OMEs, we follow Refs.~\cite{Gehrmann:2026qbl,Gehrmann:2026dai} and use IBP reduction with finite-field sampling to obtain master integrals~\cite{Chetyrkin:1980pr,Laporta:2000dsw,vonManteuffel:2012np,vonManteuffel:2014ixa,Peraro:2016wsq,Driesse:2024xad,Guan:2024byi,
Smirnov:2020quc,Usovitsch:2020jrk,Abreu:2018zmy}, which we evaluate using differential equations~\cite{Gehrmann:1999as,Henn:2013pwa,Blumlein:2009tj,Ablinger:2015tua,Lee:2017qql,Baikov:2010hf,Lee:2011jt,vonManteuffel:2019gpr,Lee:2023dtc}.

For the lower-loop ghost CTOs, we decompose large rational expressions into partial fractions~\cite{Heller:2021qkz,Singular} and reduce the integrals symbolically~\cite{Maierhofer:2017gsa,Klappert:2020nbg,Lange:2025fba,Fermat}.
We solve the differential equations for the master integrals in $t$ using an ansatz in generalized polylogarithms~\cite{Goncharov:2001iea}, with boundary values at $t=0$ given by known massive tadpole integrals~\cite{Schroder:2005va}.
Expanding the full result in $t$ for symbolic Mellin moment $n$ yields the generating-functional Feynman rule $\mathcal{R}$ and hence the required CTO Feynman rules.

Using recursion relations for the $t$ expansion, we compute the first 2000 even Mellin moments of the four-loop singlet OMEs.
We extend the approach of~\cite{Gehrmann:2023ksf} to evaluate lower-order matrix elements with CTO insertions. Combining these with the four-loop OMEs according to Eq.~(\ref{eq:OPErenorm}), we extract $\gamma^{(3)}_{qg}$, $\gamma^{(3)}_{gq}$, and $\gamma^{(3)}_{gg}$ from the remaining single poles in $\epsilon$. 
We reconstruct their all-$n$ dependence by matching the even moments to a generic ansatz of weight up to seven built from harmonic sums~\cite{Vermaseren:1998uu}, inverse powers of $n$, $n\pm1$, and $n\pm2$, and a restricted set of terms with positive powers of $n$ up to $n^2$.

\textit{Results.}
The reconstructed four-loop singlet anomalous dimensions $\gamma^{(3)}_{ij}(n)$ reproduce all known Mellin moments through $n=22$~\cite{Falcioni:2025hfz} and all previously known all-$n$ contributions~\cite{Davies:2016jie,Gehrmann:2023cqm,Falcioni:2023tzp,Davies:2017hyl,Moch:2018wjh,Falcioni:2023luc,Falcioni:2023vqq,Falcioni:2024xyt,Falcioni:2024qpd,Falcioni:2025hfz,Kniehl:2026eij}.
Since the reconstruction uses only a generic ansatz, it also provides independent all-$n$ checks of three conjectures through four loops.
We confirm the proposed relation between the quartic Casimir contributions to $\gamma_{gq}^{(3)}$ and $\gamma_{qg}^{(3)}$~\cite{Moch:2018wjh}.
The $\zeta_4$ terms agree with the lower-order prediction implied by the ``no $\pi^2$ in DIS structure functions'' conjecture~\cite{Davies:2017hyl}.
We also verify the conjectured reciprocity relations for the eigenvalues of the singlet anomalous dimension matrix~\cite{Kniehl:2026eij} by constructing the reciprocity-respecting remainders for their sum and difference.

All denominators in the ansatz occur in the result.
The apparent pole at $n=2$ is at most simple and cancels upon combining the harmonic sums.
The terms with positive powers of $n$ in their rational prefactors take the form
\begin{align}
    \gamma_{qg}^{(3)}(n) &= \frac{8}{3} \nf  \, C_F (C_A-C_F)^2\,n ~ f_5(n)  \,+\ldots{}  \,, \notag\\
    \gamma_{gq}^{(3)}(n) &= \frac{8}{3} C_F^2(C_A-C_F)^2\,n ~ f_5(n)  \, + \ldots{}  \,, \\ 
    \gamma_{gg}^{(3)}(n) &= 
      n(n+1)\Bigl[ \mathcal C_{gg,5}\,f_5(n) +\mathcal C_{gg,6}\,f_6(n)\Bigr] + \ldots{} \,, \notag
\end{align}
where the color factors $\mathcal C_{gg,5}$ and $\mathcal C_{gg,6}$ contain quartic invariants.
The functions $f_5$ and $f_6$ are combinations of harmonic sums and zeta values of weights five and six, respectively, whose large-$n$ decay compensates the growth of the polynomial prefactors.
The same $f_5$ appears in DIS coefficient functions~\cite{Vermaseren:2005qc,Moch:2008fj} and wrapping corrections~\cite{Kotikov:2007cy,Bajnok:2008qj}.

The maximally transcendental (weight-seven) terms are independent of $\nf$, vanish in the off-diagonal entries, and coincide for all $n$ in $\gamma_{qq}^{(3)}$ and $\gamma_{gg}^{(3)}$, separately for the planar and non-planar contributions.
After the appropriate color-factor replacements, the planar terms reproduce the planar four-loop twist-two anomalous dimension of $\mathcal N=4$ SYM for all even spins, including the wrapping correction~\cite{Kotikov:2007cy,Bajnok:2008qj}.
The non-planar terms reproduce all directly computed non-planar $\mathcal N=4$ moments, including the
Konishi value
$\gamma_8^{\rm np}(2)=-17280\,\zeta_5/N_c^2$,
and agree with the general-spin result
reconstructed from them~\cite{Velizhanin:2010ey,Kniehl:2021ysp}.

At the $\mathcal N=1$ supersymmetric point, $\gamma_{qq}^{(3)}+\gamma_{gq}^{(3)}-\gamma_{qg}^{(3)}-\gamma_{gg}^{(3)}$ is nonzero in $\overline{\rm MS}$, as expected since conventional dimensional regularization breaks supersymmetry.
However, the quartic Casimirs, new at four loops, cancel completely.
The remainder is planar, contains no explicit zeta values in Mellin space, and involves harmonic sums of
weight at most four, compared with weight seven in the individual anomalous dimensions.
The same pattern holds at two and three loops.

Inverse Mellin transformation~\cite{Ablinger:2009ovq,Ablinger:2012ufz} yields the four-loop splitting functions in terms of harmonic polylogarithms~\cite{Remiddi:1999ew,Gehrmann:2001pz} of weight up to six and rational factors with denominators $x$ and $x\pm1$.
These exact $x$-space expressions allow us to determine the coefficients of the small- and large-$x$ expansions analytically.
At small $x$, the expansion reads
\begin{equation}
  \label{eq:smallx}
  P_{ij}^{(3)}(x)
  = \frac{1}{x}\sum_{k=0}^{3} s_{ij;k}^{\text{LP}} L_x^k
  + \sum_{k=0}^{6} s_{ij;k}^{\text{NLP}} L_x^k
  + \order{x}\,,
\end{equation}
where $L_x=\ln x$.
At leading power (LP), we confirm the BFKL predictions~\cite{Bonvini:2018xvt} at LL for $P_{gq}^{(3)}$ and through NLL for $P_{gg}^{(3)}$ and $P_{qg}^{(3)}$.
At next-to-leading power (NLP), we confirm the predictions of Ref.~\cite{Davies:2022ofz} through NLL ($L_x^5$).
Our exact results for the remaining coefficients in \cref{eq:smallx} are new.

At LP, the NLL coefficient $s_{gq;2}^{\text{LP}}$ deviates from the Casimir-scaling approximation~\cite{Bonvini:2018xvt,Falcioni:2024xyt} by
\begin{align}
  s_{gq;2}^{\text{LP}}& - \frac{C_F}{C_A}s_{gg;2}^{\text{LP}} = \frac{128}{3}C_A^3C_F\zeta_3 + \\  \nonumber
& n_f \, C_A C_F \Bigl[
\frac{16}{9}C_A
-\frac{32}{9}C_F
+ \zeta_3 \left(\frac{128}{3}C_A -\frac{256}{3}C_F\right) \Bigr]  \,.
\end{align}
Unlike the analogous NLL violation in $P_{gq}^{(2)}$~\cite{Vogt:2004mw}, the above deviation persists at leading color.
The complete LP result for QCD is documented in the Appendix.

We see a discrepancy at NLP in the $\zeta_2$-terms at NNLL, which is similar to our earlier observations 
on the non-singlet splitting functions \cite{Gehrmann:2026qbl} and $P_{qq}^{(3)}$  \cite{Gehrmann:2026dai}. In $P^{(3)}_{gq}$, $P^{(3)}_{qg}$, and $P^{(3)}_{gg}$, this discrepancy persists even in the leading-color limit.
The differences $\Delta_{ij}= s_{ij;4}^{\text{NLP}}-\tilde{s}_{ij;4}^{\text{NLP}}$ between our result and the prediction $\tilde{s}_{ij;4}^{\text{NLP}}$ of \cite{Davies:2022ofz} are given by
\begin{align}
\Delta_{qg}={}&n_f\zeta_2\Bigl[
\frac{14}{3}C_A^3+12C_A^2C_F 
-36C_AC_F^2+24C_F^3 \nonumber\\
& +n_f\bigl(-2C_A^2+4C_AC_F\bigr) -32\frac{d_F^{abcd}d_A^{abcd}}{N_A}
\Bigr] \,, \\
\Delta_{gq}={}&\zeta_2\Bigl[
-\frac{52}{3}C_A^3C_F-8C_A^2C_F^2 +16C_AC_F^3 \nonumber\\
&-4n_f C_A^2C_F +32\frac{d_F^{abcd}d_A^{abcd}}{N_F}
\Bigr] \,, \\
\Delta_{gg}={}&\zeta_2\Bigl[
-8C_A^4 \\ \nonumber
+n_f\Bigl(& \frac{32}{3}C_A^3-24C_A^2C_F +8C_AC_F^2 +64\frac{d_F^{abcd}d_A^{abcd}}{N_A}\Bigr)\Bigr] \,. 
\end{align}

\begin{figure*}[ht]
  \centering
  \includegraphics[width=0.95\linewidth]{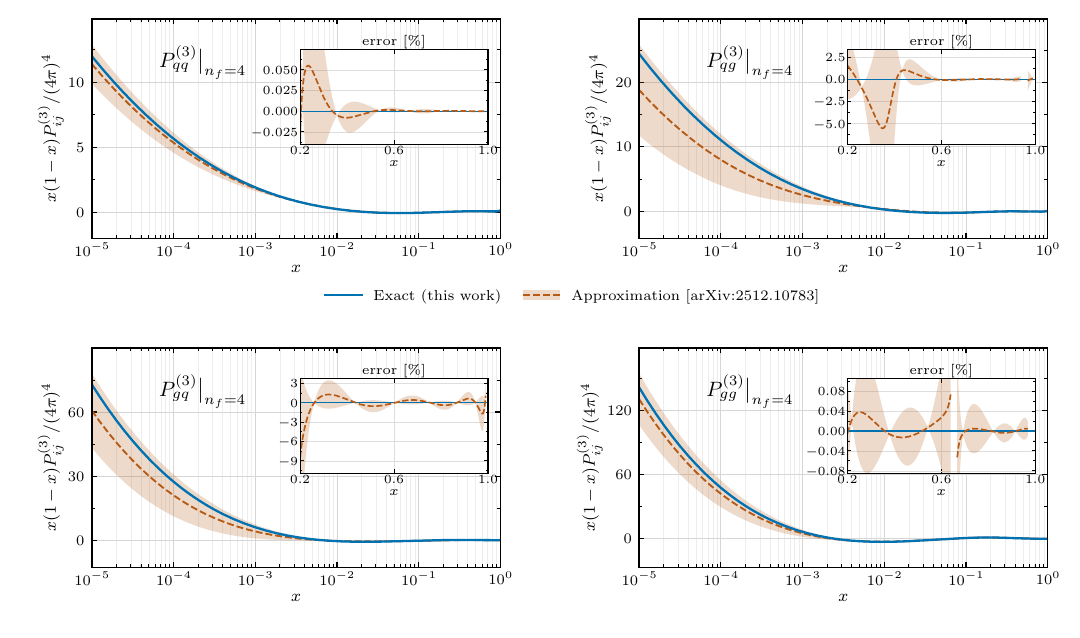} ~
  \\[-3ex]
  \caption{
    The four-loop singlet splitting functions $P^{(3)}_{ij}$, evaluated for $\nf=4$ and compared to approximations from ref.~\cite{Falcioni:2025hfz}. 
    The function are multiplied by $x(1-x) / (4 \pi)^4$ for presentation.
  }
  \label{fig:P3results}
\end{figure*}

At large $x$, the four-loop splitting functions have the expansions
\begin{align} 
  \label{eq:xto1limit:gg}
  P^{(3)}_{gg} &= A^{(4)}_g \left[\frac{1}{1-x}\right]_+ +   B^{(4)}_g \, \delta(1-x) \nonumber\\
               & +  C^{(4)}_g \log(1-x) +  D^{(4)}_g - A^{(4)}_g + \mathcal{O}(1-x)\,, \\
  \label{eq:xto1limit:ij}
  P^{(3)}_{ij} &= \sum_{k=0}^{6} l_{ij;k}\, L_{1-x}^k \;+\; \order{1-x}  \,, \quad i\neq j  \,,
\end{align}
where $L_{1-x}=\log(1-x)$.
We reproduce the gluon cusp anomalous dimension $A^{(4)}_g$~\cite{Henn:2019swt,vonManteuffel:2020vjv}, the gluon virtual anomalous dimension $B^{(4)}_g$~\cite{Gehrmann:2026qbl,Moch:2026qsw,Gehrmann:2026cwg}, and the coefficients $C^{(4)}_g$ and $D^{(4)}_g$ predicted from lower orders~\cite{Dokshitzer:2005bf,Basso:2006nk}.
For the off-diagonal entries, we confirm the coefficients through NNLL ($k=6,5,4$)~\cite{Soar:2009yh,Almasy:2015dyv}.
Our exact results for $l_{ij;k}$ with $0\leq k\leq3$ are new.

With the exact splitting functions in hand, we can now test how accurately the approximations of Ref.~\cite{Falcioni:2025hfz}, based on Mellin moments and endpoint constraints, reproduce the $x$ dependence.
As \cref{fig:P3results} shows, the exact results lie within the quoted uncertainty bands throughout the plotted range, with particularly close agreement for the diagonal splitting functions.
At small $x$, however, the off-diagonal approximations carry large uncertainties, and the exact results lie near the upper edges of the bands.
At moderate and large $x$, the central approximations generally agree with the exact results to within a few percent.
The large-$x$ behavior of $P_{gq}^{(3)}$ stands out for the very slow convergence of its logarithmic approximation, a feature already seen at three loops in $P_{gq}^{(2)}$~\cite{Soar:2009yh,Almasy:2010wn}.

The exact results in $n$ and $x$ space, their small- and large-$x$ expansions, and numerical parametrizations with absolute precision better than $10^{-5}$ suitable for PDF evolution codes are provided as ancillary files.

\textit{Conclusions.}
The anomalous dimensions of twist-two operators determine the 
QCD splitting functions. We developed a novel method to compute 
the Feynman rules for the gauge-variant operators that enter the 
renormalization of these operators,  based on a generating functional, 
and demonstrated how a mass regulator can be introduced 
consistently to facilitate their evaluation from operator matrix 
elements. These innovations enabled us to compute the four-loop 
singlet anomalous dimensions for arbitrary $n$ and to extract 
analytical forms for the splitting functions at this loop order. 

Our results reveal a number of interesting structural properties of the splitting functions, validate 
previously derived approximations, and 
allow to test various predictions for their behavior at large and small 
$x$.  They also enable fully consistent fits of parton distributions at 
N3LO, thereby opening up a new era of precision predictions for 
hadron collider cross sections.

\textit{Acknowledgments.}
This work has been supported by the European Research Council (ERC) under the European Union's Horizon 2020 research and innovation programme grant agreement 101019620 (ERC Advanced Grant TOPUP), by the Swiss National Science Foundation (SNF) under contract
240015, and by the National Natural Science Foundation of China under Grant No. 12647103.

\bibliography{main}

\appendix

\begin{widetext}

\section{Singlet splitting functions in the small-$x$ limit}
\label{app:smallx}

We present the leading-power, small-$x$ expansions (see \cref{eq:smallx}) of the splitting functions $P^{(3)}_{gg} \,, P^{(3)}_{gq}\,, P^{(3)}_{qg}$ in QCD with $N_c=3$ and $\nf$ light quark flavors:
\begin{align}
\frac{xP_{qg}^{(3)}(x)}{\nf} &= \Bigg\{2304\,\zeta_3
    + \frac{10496}{9}
  \Bigg\} L_x^2
\nonumber\\&\quad
  + \Bigg\{- 2976\,\zeta_4
    + \frac{2816}{3}\zeta_3
    - 13728\,\zeta_2
    + \frac{628624}{9}
  + \Bigl(\frac{896}{3}\zeta_3
    - \frac{2944}{81}\zeta_2
    + \frac{3200}{243}
  \Bigr)
  \,\nf
  \Bigg\} L_x
\nonumber\\&\quad
  - 41248\,\zeta_5
    + \frac{26240}{27}\zeta_3\zeta_2
    - \frac{783680}{9}\zeta_4
    - \frac{6020944}{81}\zeta_3
    - \frac{7775296}{81}\zeta_2
    + \frac{14845295}{27}
\nonumber\\&\quad
  + \Bigl(\frac{374336}{243}\zeta_4
    + \frac{95168}{243}\zeta_3
    - \frac{65240}{81}\zeta_2
    - \frac{2359606}{2187}
  \Bigr)
  \,\nf
\nonumber\\&\quad
  + \Bigl(- \frac{3200}{81}\zeta_3
    + \frac{13376}{2187}
  \Bigr)
  \,\nf^2
  +\mathcal{O}\!\left(xL_x^6\right)\,,
\label{eq:smallx-lp-qg}
\\[2ex]
xP_{gq}^{(3)}(x) &= - 3072\,\zeta_3\,L_x^3
\nonumber\\&\quad
  + \Bigg\{2880\,\zeta_4
    - 23808\,\zeta_3
    + 8576\,\zeta_2
    - \frac{308480}{9}
  + \Bigl(\frac{1664}{27}\zeta_2
    - \frac{345152}{729}
  \Bigr)
  \,\nf
  \Bigg\} L_x^2
\nonumber\\&\quad
  + \Bigg\{\frac{716416}{9}\zeta_5
    + \frac{103936}{3}\zeta_3\zeta_2
    + \frac{919424}{9}\zeta_4
    - \frac{49600}{9}\zeta_3
    + \frac{1099456}{9}\zeta_2
    - \frac{19195448}{27}
\nonumber\\&\quad
  + \Bigl(\frac{98816}{243}\zeta_4
    + \frac{117760}{243}\zeta_3
    + \frac{898496}{243}\zeta_2
    - \frac{28310656}{2187}
  \Bigr)
  \,\nf
\nonumber\\&\quad
  + \Bigl(- \frac{5632}{81}\zeta_3
    + \frac{13568}{729}\zeta_2
    - \frac{115712}{6561}
  \Bigr)
  \,\nf^2
  \Bigg\} L_x
\nonumber\\&\quad
  + \frac{257739232}{729}\zeta_6
    - \frac{2384896}{243}\zeta_3^2
    + \frac{19607392}{27}\zeta_5
    - \frac{2618240}{81}\zeta_3\zeta_2
    + \frac{128292088}{243}\zeta_4
    + \frac{389760752}{729}\zeta_3
\nonumber\\&\quad
  {}+ \frac{208161488}{243}\zeta_2
    - \frac{3190692290}{729}
\nonumber\\&\quad
  + \Bigl(- \frac{793216}{81}\zeta_5
    + \frac{796160}{243}\zeta_3\zeta_2
    + \frac{9043072}{729}\zeta_4
    + \frac{15002848}{2187}\zeta_3
    + \frac{75053392}{6561}\zeta_2
    - \frac{370981516}{6561}
  \Bigr)
  \,\nf
\nonumber\\&\quad
  + \Bigl(- \frac{27776}{243}\zeta_4
    + \frac{150016}{729}\zeta_3
    + \frac{11872}{243}\zeta_2
    + \frac{9753544}{19683}
  \Bigr)
  \,\nf^2
\nonumber\\&\quad
  + \Bigl(\frac{1024}{81}\zeta_3
    - \frac{512}{243}
  \Bigr)
  \,\nf^3
  +\mathcal{O}\!\left(xL_x^6\right)\,,
\label{eq:smallx-lp-gq}
\\[2ex]
xP_{gg}^{(3)}(x) &= - 6912\,\zeta_3\,L_x^3
\nonumber\\&\quad
  + \Bigg\{6480\,\zeta_4
    - 57024\,\zeta_3
    + 19296\,\zeta_2
    - 77120
  + \Bigl(- 128\,\zeta_3
    + \frac{416}{3}\zeta_2
    - \frac{86720}{81}
  \Bigr)
  \,\nf
  \Bigg\} L_x^2
\nonumber\\&\quad
  + \Bigg\{199584\,\zeta_5
    + 93312\,\zeta_3\zeta_2
    + 275616\,\zeta_4
    - 75312\,\zeta_3
    + 306048\,\zeta_2
    - \frac{5003648}{3}
\nonumber\\&\quad
  + \Bigl(- \frac{8864}{3}\zeta_4
    + \frac{119744}{27}\zeta_3
    + \frac{69184}{9}\zeta_2
    - \frac{7618240}{243}
  \Bigr)
  \,\nf
\nonumber\\&\quad
  + \Bigl(- \frac{13760}{81}\zeta_3
    + \frac{31552}{729}\zeta_2
    - \frac{308944}{6561}
  \Bigr)
  \,\nf^2
  \Bigg\} L_x
\nonumber\\&\quad
  + 576288\,\zeta_6
    - 24192\,\zeta_3^2
    + 1883376\,\zeta_5
    - 15840\,\zeta_3\zeta_2
    + 1495800\,\zeta_4
    + 1124376\,\zeta_3
\nonumber\\&\quad
  {}+ 2158016\,\zeta_2
    - \frac{94867942}{9}
\nonumber\\&\quad
  + \Bigl(- \frac{2108576}{81}\zeta_5
    + \frac{206080}{243}\zeta_3\zeta_2
    + \frac{456652}{81}\zeta_4
    + \frac{9049040}{243}\zeta_3
    + \frac{24237524}{729}\zeta_2
    - \frac{11298559}{81}
  \Bigr)
  \,\nf
\nonumber\\&\quad
  + \Bigl(- \frac{32720}{81}\zeta_4
    + \frac{1952}{27}\zeta_3
    + \frac{66532}{243}\zeta_2
    + \frac{17890225}{19683}
  \Bigr)
  \,\nf^2
\nonumber\\&\quad
  + \Bigl(\frac{704}{27}\zeta_3
    - \frac{2912}{729}
  \Bigr)
  \,\nf^3
  +\mathcal{O}\!\left(xL_x^6\right)\,.
\label{eq:smallx-lp-gg}
\end{align}

The leading-power, small-$x$ contribution to $P_{qq}^{(3)}$ arises entirely from its pure-singlet component and was presented in Ref.~\cite{Gehrmann:2026dai}.
The results for a generic gauge group can be found in the ancillary files.

\end{widetext}

\end{document}